\documentclass{raa}

\usepackage{graphicx,times, booktabs}
\usepackage{natbib}
\usepackage{amssymb,amsmath}
\bibpunct{(}{)}{;}{a}{}{,}

\usepackage[pagebackref=true]{hyperref}

\newcommand{\gbot}{\gamma_{\rm BOT}}

\newcommand{\gL}{\gamma'}
\newcommand{\Oeff}{\Omega_{\rm eff}}
\newcommand{\VthR}{\widetilde{v}_{th,b}}
\newcommand{\zetae}{\zeta_e}
\newcommand{\zetabR}{\zeta_{b,R}}

\begin{document}

\title{Spectrum-Mediated Relativistic Suppression of Langmuir-Wave Growth in Solar Energetic Particle Beams}

\author{Vivek Shrivastav\inst{1},
        Mani K Chettri\inst{1},
        Rupak Mukherjee\inst{1}, and
        Hemam D. Singh\inst{2,*}
        \footnotetext{$*$Corresponding author: hemam.singh@nsut.ac.in}}

\institute{Department of Physics, Sikkim University,
           Gangtok, Sikkim 737102, India
     \and
           Department of Physics, Netaji Subhas University of Technology,
           New Delhi 110078, India
     \vs\no \\
     {\small Accepted for publication in Research in
     Astronomy and Astrophysics (RAA)}
}

\volnopage{Vol.0 (202x) No.0, 000--000}
\setcounter{page}{1}

\abstract{Solar energetic particle (SEP) electron beams generate Langmuir waves through bump-on-tail (BOT) free energy, but spacecraft wave-power trends are not automatically identical to linear growth-rate trends. Motivated by recent multi-spacecraft observations, we develop a spectrum-coupled theory for the Lorentz-factor dependence of the linear BOT growth rate and state explicitly where a wave-kinetic forward model is required before comparing with radio or electric-field power spectral density. For a dilute beam at fixed density, the relativistic reactive BOT growth rate scales as $\Gamma_{\mathrm{BOT}} \propto \gamma_b^{-1}$: the beam response is reduced by the longitudinal-mass factor $m_{\mathrm{eff}} = m\gamma_b^3$, but the background Langmuir frequency remains $\omega_{pe}$, so the rate is not proportional to $\Omega_{\mathrm{eff}} = \omega_{pe}/\gamma_b^{3/2}$. Numerical solution of the warm-beam dispersion relation confirms this cold-beam scaling; finite temperature makes the fitted slope slightly shallower. For a family of drifting-Maxwellian beams with prescribed density
scaling $n_b(\gamma_b)\propto\gamma_b^{-\eta}$, the cold reactive
growth rate scales as
$\Gamma_{\mathrm{BOT}}\propto\gamma_b^{-(1+\eta/3)}$.
An illustrative connection to the SEP spectrum follows by assuming
that a fraction of the particles selected within a specified energy
and pitch-angle interval constitutes the modeled beam. For a fixed narrow linear energy interval, an energy-independent
pitch-angle factor, and a locally energy-independent participating
fraction, the ultrarelativistic limit gives $\eta\simeq\delta$
for $J(E)\propto E^{-\delta}$, recovering $s_{\Gamma} = -(1 + \delta/3)$; other interval definitions shift the coefficient. Within the cold reactive approximation, a steeper prescribed decline
in beam density strengthens the relativistic suppression of linear
BOT growth; comparison with observed wave power additionally requires
a wave-kinetic forward model.
\keywords{bump-on-tail instability --- kinetic theory --- Langmuir waves ---
          plasma dispersion function --- relativistic plasma ---
          solar energetic particles --- two-stream instability ---
          warm-kinetic theory --- Z-function}
}

\authorrunning{V. Shrivastav et al.}
\titlerunning{Spectrum-Mediated Relativistic Suppression of Langmuir-Wave Growth in SEP Beams}

\maketitle

\section{Introduction}
\label{sec:intro}

Solar energetic particle (SEP) electron beams propagating through the solar wind
can excite Langmuir waves near the local electron plasma frequency
$\omega_{pe}$ \citep{kiepenheuer195765,drummond1962,vedenov1962,melrose2017,reid2014}.
These beam-driven waves are central to the interpretation of type III radio
bursts and have been observed in situ over several decades
\citep{gurnett1975electron,lin1981,ergun1998,pulupa,maksimovic2020,kouloumvakos2022,reames1999}.
SEP electron energy spectra are commonly described locally by power laws,
$J(E)\propto E^{-\delta}$, although curvature, broken slopes, and transport modification are frequent in real events \citep{reames1999,reames2021solar,reames2022,reames2023,bian2022transport,pecora2021parker,subashchandar2025parallel}.
Recent multi-spacecraft observations with Wind, Solar Orbiter, STEREO-A,
and Parker Solar Probe have greatly expanded the observational picture of
SEP electron transport in the inner heliosphere
\citep{maksimovic2020,mccomas2019probing,schwadron2021new,
kouloumvakos2022,dresing2023,khoo2024,kouloumvakos2024multi,
dalla2025solar,lavasa2026multi,rodriguez2025}.

More directly, energy-resolved Solar Orbiter observations show that local
Langmuir-wave excitation can be weak during the earliest, higher-energy
part of an electron event and become strong as slower electrons arrive.
For the 2021 October 9 event, the first-arriving $\sim80$~keV electrons
produced no detectable Langmuir-wave enhancement, whereas the subsequent
arrival of $\sim50$~keV electrons coincided with the onset of strong
Langmuir-wave activity \citep{lorfing}. At STEREO-A,
Kollhoff et al.\ (2021) likewise found intense Langmuir-wave packets whose
onset was consistent with the arrival of electrons near $\sim5$~keV, with
an inferred exciter energy of order $2$~keV
\citep{kollhoff2021first}.

The observable in such studies is typically wave electric-field power, radio
emission, or a related power spectral density (PSD), not the linear temporal
growth rate itself.  This distinction is essential.
A measured PSD trend reflects linear growth, damping, finite interaction time,
quasi-linear relaxation, pitch-angle transport, and nonlinear saturation.
Motivated by the SEP observations, this paper investigates the
relativistic BOT instability using a family of drifting-Maxwellian
beams with prescribed densities, drift velocities, and thermal widths.
We parameterize the density dependence as
$n_b(\gamma_b)\propto\gamma_b^{-\eta}$ and examine its relation to
the observed SEP spectral index under explicit assumptions about
energy and pitch-angle selection and the participating fraction. Using this framework, we derive the Lorentz-factor scaling of the linear BOT growth rate analytically and verify the predicted scaling through numerical solutions of the reduced warm-beam dispersion relation.

For a fixed beam density, the cold reactive relativistic BOT result is
unambiguous.  The beam contribution is reduced by the longitudinal-mass factor
$m_{\rm eff}=m\gamma_b^3$ \citep{bret2009weibel, shrivastav2026suppression}; because the reactive cubic contains
the beam response to the two-thirds power while the background Langmuir
oscillation remains at $\omega_{pe}$, the maximum growth rate scales as
$\Gamma_{\rm BOT}\propto\gamma_b^{-1}$, not as
$\Omega_{\rm eff}\propto\gamma_b^{-3/2}$.
The fixed-density calculation is therefore not sufficient to interpret
multi-energy SEP observations, because particles at different Lorentz factors are
sampled from different parts of the source spectrum and from different
instrumental energy intervals.

The central contribution of this paper is to separate these two pieces.
First, we write the reduced warm-beam BOT dispersion relation in plasma-dispersion
function form, retaining the effective beam response and the longitudinal
resonance-width contraction.  This is a narrow-spread approximation appropriate
for non-relativistic rest-frame thermal motion, not a full Maxwell-Jüttner or
measured-distribution relativistic susceptibility.
Second, we introduce an explicit beam-density exponent $\eta$ defined by
$n_b(\gamma_b)\propto\gamma_b^{-\eta}$.  The resulting linear growth-rate slope is
$-(1+\eta/3)$ in the ultrarelativistic limit. Under the assumed density mapping, a fixed narrow
linear energy interval and energy-independent pitch-angle conversion
and participating fraction give $\eta\simeq\delta$, so the limiting
form becomes $-(1+\delta/3)$.
For fixed fractional energy intervals, logarithmic bins, resonance-selected
intervals, or energy-dependent anisotropy, $\eta$ is shifted and the coefficient
of the spectral term changes.

The paper is organized as follows.
Section~\ref{sec:kinetic_theory} derives the non-relativistic BOT dispersion
relation in $Z$-function form and states the local nature of the bump model.
Section~\ref{sec:rel_extension} gives the reduced relativistic warm-beam
approximation and the fixed-density $\gamma_b^{-1}$ scaling.
Section~\ref{sec:spectrum} couples the growth rate to the SEP spectrum through a
general density exponent and derives the limiting cases.
Section~\ref{sec:numerical} presents numerical checks of the reduced dispersion
relation and of the spectrum-coupled scaling.
Section~\ref{sec:predictions} gives conditional observational tests.
Section~\ref{sec:discussion} discusses the growth-to-PSD gap, the role of energy
band selection, and limitations.
Section~\ref{sec:conclusions} summarizes.

\section{Kinetic BOT Dispersion Relation in Z-Function Form}
\label{sec:kinetic_theory}

\subsection{Local bump-on-tail model}

Spatially localized power-law electron injections can
develop positive velocity-space gradients during propagation and excite
Langmuir waves \citep{kontar2009onsets,reid2010density}.
Here we prescribe a local drifting-Maxwellian beam to examine its
linear stability, following established electrostatic instability
treatments \citep{gary1985electrostatic}. This modeling approach has
also been applied to terrestrial foreshock beams using parameters
fitted to measured local distributions \citep{soucek2019direct}.
In our calculation, the beam density, drift, and thermal width are
prescribed inputs. The SEP spectra motivate the density-scaling study
in Section~\ref{sec:spectrum}, where the connection between selected
particles and the modeled beam is specified through explicit
selection and participation assumptions.

We therefore write a standard one-dimensional drifting beam on a solar-wind
background \citep{krucker1999origin,gary1993,sturrock1964,melrose2017, hess2010growth},
\begin{linenomath*}
\begin{equation}
  f_0(v) = \frac{n_0-n_b}{n_0}\,f_M(v;\,0,\,v_{th,e})
          + \frac{n_b}{n_0}\,f_M(v;\,v_{0b},\,v_{th,b})\,,
  \label{eq:BOT}
\end{equation}
\end{linenomath*}
where $f_M(v;\mu,\sigma)=(2\pi\sigma^2)^{-1/2}\exp[-(v-\mu)^2/2\sigma^2]$ is a
one-dimensional Maxwellian with drift $\mu$ and rms width $\sigma$.
The beam-to-background density ratio is $\alpha\equiv n_b/n_0\ll1$.
Equation~(\ref{eq:BOT}) is not a global fit to the measured SEP spectrum, but a
local analytic proxy for an unstable velocity-space component.  For an
event-specific reduced parallel distribution
$F_\parallel(v_\parallel)=F_{\rm bg}+F_b$, its parameters would be defined by
$n_b=\int F_b\,dv_\parallel$,
$v_{0b}=n_b^{-1}\int v_\parallel F_b\,dv_\parallel$, and
$v_{th,b}^2=n_b^{-1}\int(v_\parallel-v_{0b})^2F_b\,dv_\parallel$; instability
additionally requires $\partial F_\parallel/\partial v_\parallel>0$ near the
resonant phase velocity. In the present scaling calculation, $n_b$, $v_{0b}$, and $v_{th,b}$
are prescribed model parameters. The relation
$n_b(\gamma_b)\propto\gamma_b^{-\eta}$ specifies how the beam density
varies across the modeled family; it is not the energy spectrum of
a single Maxwellian. Its possible connection to the observed SEP
spectral index is conditional on the additional assumptions stated
in Section~\ref{sec:spectrum}.

The free energy is the positive velocity-space gradient on the low-velocity side
of the drifting component, which requires a sufficiently separated beam and a
local minimum between the background and beam populations. Kappa distributions describe suprathermal power-law
tails in solar-wind electron populations; turbulent relaxation provides
a possible formation mechanism under quiet-time conditions
\citep{yoon2024nonthermal}. For drifting electron populations,
suprathermal tails can modestly affect linear growth at sufficiently
large beam drift-to-thermal-speed ratios while substantially modifying
nonlinear radio emission \citep{lazar2023kappa}. We retain the
drifting-Maxwellian model as an idealized baseline. Extending the
present scaling study to Kappa distributions requires evaluating
their corresponding growth rates with consistently specified
densities, drifts, and thermal widths.

\subsection{Derivation of the Z-function dispersion relation}
\label{ssec:zderiv}

For longitudinal electrostatic perturbations, the kinetic dielectric function
is \citep{fried1961,stix1992,krall1973}
\begin{linenomath*}
\begin{equation}
  \varepsilon(k,\omega)
    = 1 - \frac{\omega_{pe}^2}{k^2}\!
      \int_{-\infty}^{\infty}\frac{\partial f_0/\partial v}{v - \omega/k}\,dv
    = 0\,.
  \label{eq:dielectric}
\end{equation}
\end{linenomath*}
We evaluate the two contributions from Eq.~(\ref{eq:BOT}) separately.

The background-electron susceptibility is obtained by substituting
$f_M(v;0,v_{\rm th,e})$ into Eq.~(\ref{eq:dielectric}) and using the standard plasma
dispersion function $Z(\zeta)$, together with
$Z'(\zeta)=-2[1+\zeta Z(\zeta)]$:
\begin{linenomath*}
\begin{equation}
  \chi_e = -\frac{(1-\alpha)\,\omega_{pe}^2}{2k^2v_{th,e}^2}\,Z'(\zeta_e)\,,
  \qquad
  \zeta_e = \frac{\omega}{\sqrt{2}\,k\,v_{th,e}}\,.
  \label{eq:chi_bg}
\end{equation}
\end{linenomath*}

The beam susceptibility is obtained in the same manner. Because the beam
Maxwellian is centered at $v_{0b}$, setting $u=v-v_{0b}$ reduces the beam
integral to the same form as Eq.~(\ref{eq:chi_bg}), with the replacement
$\omega/k \rightarrow (\omega-kv_{0b})/k$:
\begin{linenomath*}
\begin{equation}
  \chi_b = -\frac{\alpha\,\omega_{pe}^2}{2k^2v_{th,b}^2}\,Z'(\zeta_b)\,,
  \qquad
  \zeta_b = \frac{\omega - k\,v_{0b}}{\sqrt{2}\,k\,v_{th,b}}\,.
  \label{eq:chi_beam}
\end{equation}
\end{linenomath*}
In the cold-beam limit $v_{th,b}\to 0$, $|\zeta_b|\to\infty$,
$Z'(\zeta_b)\to 1/\zeta_b^2$, and
$\chi_b\to -\alpha\,\omega_{pe}^2/(\omega-kv_{0b})^2$ recovers the standard
reactive beam susceptibility \citep{krall1973}.
Whether this large-argument limit applies to SEP beams is set by the size of
$|\zeta_b|$ at the growing root, where the frequency deviation
$|\omega-kv_{0b}|$ is small; we evaluate it in Section~\ref{ssec:reactive} and
find the beams to be only marginally reactive, so the full Z-function form is
retained and solved numerically.

Combining the background and beam susceptibilities through
$\varepsilon=1+\chi_e+\chi_b=0$ gives the full BOT dispersion relation:

\begin{linenomath*}
\begin{equation}
  1
  - \frac{(1-\alpha)\,\omega_{pe}^2}{2k^2v_{th,e}^2}\,Z'(\zetae)
  - \frac{\alpha\,\omega_{pe}^2}{2k^2v_{th,b}^2}\,Z'(\zeta_b)
  = 0\,.
  \label{eq:BOT_disp}
\end{equation}
\end{linenomath*}
This is the non-relativistic BOT kinetic dispersion relation in closed
Z-function form, asymmetric in the two thermal velocities, written here in
the form appropriate for the SEP beam--solar-wind parameter regime.
In the limits $v_{th,e}\to 0$ and $v_{th,b}\to 0$ simultaneously,
Eq.~(\ref{eq:BOT_disp}) reduces to the cold two-stream dispersion relation
with $n_b/n_0=\alpha$ \citep{krall1973}, since $Z'(\zeta)\to1/\zeta^2$ for
$|\zeta|\to\infty$.

\subsection{Cold-beam BOT growth rate}

In the dilute-beam reactive limit ($\alpha\ll 1$, $|\zeta_b|\gg 1$,
$|\zeta_e|\gg 1$ with $v_{0b}\gg v_{th,e}$), the BOT instability near
$kv_{0b}\approx\omega_{pe}$ is a cubic resonance \citep{krall1973,gary1993}:
\begin{linenomath*}
\begin{equation}
  \gbot = \frac{\sqrt{3}}{2}\left(\frac{\alpha}{2}\right)^{1/3}\omega_{pe}\,.
  \label{eq:BOT_growth_NR}
\end{equation}
\end{linenomath*}
This $n_b^{1/3}$ dependence is central to the main result that follows.

\section{Relativistic Extension: $\Oeff$ and $\VthR$}
\label{sec:rel_extension}

\subsection{Relativistic beam susceptibility}

For a beam with drift $v_{0b}$ comparable to $c$, the Lorentz factor
$\gL=(1-v_{0b}^2/c^2)^{-1/2}$ is significant.
The longitudinal-mass enhancement \citep{bret2009weibel}
\begin{linenomath*}
\begin{equation}
  m_{\rm eff} = m\gL^3\,,
  \label{eq:meff}
\end{equation}
\end{linenomath*}
enters the linearized relativistic equation of motion and reduces the beam
contribution to the plasma response by $\gL^{-3}$, giving an effective plasma
frequency
\begin{linenomath*}
\begin{equation}
  \Oeff \equiv \frac{\omega_{pe}}{\gL^{3/2}}\,.
  \label{eq:Oeff}
\end{equation}
\end{linenomath*}

\subsection{Relativistic contraction of the beam resonance width}

A second, independent relativistic modification arises from the beam thermal
velocity.
For a beam with isotropic thermal speed $v_{th,b}$ in its rest frame
(non-relativistic, $v_{th,b}\ll c$), only the longitudinal ($\parallel
\hat{k}$) momentum component enters the resonance condition.
The Lorentz boost of the longitudinal momentum spread from rest frame to
lab frame is given by the standard four-momentum transformation:
\begin{linenomath*}
\begin{equation}
  \Delta p_{\parallel,{\rm lab}}
    = \gL\!\left(\Delta p_{\parallel,{\rm rest}}
      + \frac{v_{0b}}{c^2}\,\Delta E_{\rm rest}\right).
  \label{eq:boost_full}
\end{equation}
\end{linenomath*}
For non-relativistic thermal motion in the rest frame,
$\Delta p_{\parallel,{\rm rest}} \sim m\,v_{th,b}$ and
$\Delta E_{\rm rest} \sim m\,v_{th,b}^2$, so the energy-spread term satisfies
\begin{linenomath*}
\begin{equation*}
  \frac{v_{0b}}{c^2}\,\Delta E_{\rm rest}
    \sim \frac{v_{0b}}{c}\,\frac{v_{th,b}}{c}\,m\,v_{th,b}
    \ll m\,v_{th,b}\,,
\end{equation*}
\end{linenomath*}
and is smaller than the momentum-spread term by $O(v_{th,b}/c)\ll 1$.
Dropping this sub-leading contribution gives
$\Delta p_{\parallel,{\rm lab}} \simeq \gL\,m\,v_{th,b,\parallel}$.
For an isotropic rest-frame distribution, $v_{th,b,\parallel} = v_{th,b}$
in order of magnitude (absorbing the $1/\sqrt{3}$ projection factor into the
thermal-width definition without loss of generality).
Converting from momentum spread to velocity spread via the relativistic
relation $\Delta v = \Delta p_{\parallel,{\rm lab}}/(m\gL^3) = v_{th,b}/\gL^2$
defines the relativistically contracted longitudinal resonance width
\begin{linenomath*}
\begin{equation}
  \VthR \equiv \frac{v_{th,b}}{\gL^2}\,.
  \label{eq:Vthr}
\end{equation}
\end{linenomath*}
At $\gL=1$, $\VthR=v_{th,b}$ (non-relativistic limit); $\VthR$ decreases as
$\gL^{-2}$ for relativistic beams, meaning the relativistic beam is
effectively colder in the resonant-interaction sense.

\subsection{Relativistic BOT dispersion relation}

Applying both modifications to Eq.~(\ref{eq:BOT_disp}), the beam
susceptibility becomes
\begin{linenomath*}
\begin{equation}
  \chi_{b,R} = -\frac{\alpha\,\Oeff^2}{2k^2\VthR^2}\,Z'(\zetabR)\,,
  \label{eq:chi_beam_rel}
\end{equation}
\end{linenomath*}
with
\begin{linenomath*}
\begin{equation}
  \zetabR
    = \frac{\omega - k\,v_{0b}}{\sqrt{2}\,k\,\VthR}
    = \frac{\gL^2\,(\omega - k\,v_{0b})}{\sqrt{2}\,k\,v_{th,b}}\,.
  \label{eq:zeta_bR}
\end{equation}
\end{linenomath*}
The background electron susceptibility is unchanged (Eq.~\ref{eq:chi_bg}),
since the thermal solar-wind electrons are non-relativistic.
The relativistic BOT dispersion relation is therefore
\begin{linenomath*}
\begin{equation}
  1
  - \frac{(1-\alpha)\,\omega_{pe}^2}{2k^2v_{th,e}^2}\,Z'(\zetae)
  - \frac{\alpha\,\Oeff^2}{2k^2\VthR^2}\,Z'(\zetabR)
  = 0\,.
  \label{eq:BOT_rel}
\end{equation}
\end{linenomath*}
Equation~(\ref{eq:BOT_rel}) is a reduced narrow-spread relativistic warm-beam BOT
dispersion relation.  It is obtained by applying the longitudinal inertial
factor and the transformed longitudinal resonance width to the non-relativistic
Gaussian susceptibility \citep{bret2009weibel}.  Its domain of validity is deliberately
limited: the rest-frame thermal motion must be non-relativistic
($v_{th,b}\ll c$), the spread must be narrow compared with the drift, and the
unstable feature must be representable by a local drifting component.  A full
relativistic kinetic calculation would integrate over a boosted momentum-space
distribution, retain $v(p)=p/[m\gamma(p)]$ in the resonance denominator, and use a
measured or transport-derived electron distribution rather than the Gaussian
model of Eq.~(\ref{eq:BOT}).  The reduced form is used here to isolate the
scaling of the linear BOT root, not to replace such an event-specific kinetic
calculation.

Equation~(\ref{eq:BOT_rel}) reduces to the non-relativistic relation
Eq.~(\ref{eq:BOT_disp}) as $\gL\to1$, and its cold-beam limit ($v_{th,b}\to0$)
recovers the cold-fluid relativistic beam susceptibility
$\chi_{b,R}\to-\alpha\Oeff^2/(\omega-kv_{0b})^2$.

\subsection{The reactive BOT limit applies to SEP beams: Z-function argument
and warm-beam corrections}
\label{ssec:reactive}

At the BOT resonance both $\omega\approx\omega_{pe}$ and
$kv_{0b}\approx\omega_{pe}$ hold simultaneously, so $|\omega-kv_{0b}|$ is
the complex frequency deviation of the growing root, not $\omega_{pe}$.
For the relativistic reactive cubic this deviation is
$|\omega-kv_{0b}|=(\alpha/2)^{1/3}\Oeff^{2/3}\omega_{pe}^{1/3}
=(\alpha/2)^{1/3}\omega_{pe}/\gL$ (cf.\ Eq.~\ref{eq:BOT_growth_rel}).
Substituting into Eq.~(\ref{eq:zeta_bR}) at the resonance
$kv_{0b}\approx\omega_{pe}$:
\begin{linenomath*}
\begin{equation}
  |\zetabR|
    = \left(\frac{\alpha}{2}\right)^{1/3}
      \frac{\gL\,v_{0b}}{\sqrt{2}\,v_{th,b}}
    \approx 0.038\,\gL\,\frac{v_{0b}}{v_{th,b}}\,,
  \label{eq:zeta_estimate}
\end{equation}
\end{linenomath*}
with $(\alpha/2)^{1/3}/\sqrt{2}\approx0.038$ for $\alpha=3\times10^{-4}$.
Note that $|\zetabR|\propto\gL$ (not $\gL^2$): the relativistic
$\gL^{-1}$ reduction of the growing-root deviation cancels one power of the
$\gL^2$ from the contracted resonance width $\VthR$.
For the model range $v_{th,b}/v_{0b}\sim0.02$--$0.05$
and $\gL\sim1.1$--$2.6$ this gives $|\zetabR|\sim1$--$5$
(Fig.~\ref{fig:zeta_check}); the estimate reproduces the $|\zetabR|$ extracted
from the numerical growing root to $\sim1\%$.  The modeled SEP beams are thus in a
marginal reactive regime: $|\zetabR|$ exceeds unity but only reaches
$\approx3$ for the fiducial beam at the highest observed $\gL$.

The large-argument asymptotic expansion of $Z'(\zeta)$ for real $\zeta$ is
\begin{linenomath*}
\begin{equation}
  Z'(\zeta) = \frac{1}{\zeta^2}\left(1 + \frac{3}{2\zeta^2}
    + \cdots\right) - 2i\sqrt{\pi}\,\zeta\,e^{-\zeta^2}\,.
  \label{eq:Zp_asymp_full}
\end{equation}
\end{linenomath*}
With $|\zetabR|\sim1$--$5$ the leading warm-beam term $3/(2\zetabR^2)$ is not
small: it is $\approx6\%$ of $\chi_{b,R}$ at $|\zetabR|=5$ but tens of percent
for $|\zetabR|\lesssim3$, where the expansion fails altogether.  The cold-beam
reactive formula Eq.~(\ref{eq:BOT_growth_rel}) therefore gives only the leading
$\gL^{-1}$ scaling; warm-beam corrections are significant at the lower $\gL$,
and the full Z-function dispersion relation must be solved numerically.  This is
done in Section~\ref{sec:numerical}: the warm numerical growth rate lies
$\sim10$--$20\%$ below the cold value at low $\gL$ and converges onto it as
$\gL$ rises, and a power-law fit gives an exponent of $\approx-0.8$ (warm) and
$-0.99$ (cold) over the parameters examined.  The cold fit supports the
$\gL^{-1}$ reactive scaling; the warm fit is shallower, so the $\gL^{-1}$ law
should be read as the cold-beam leading behaviour rather than a value the warm
solution reproduces exactly (Section~\ref{ssec:numgrowth},
Fig.~\ref{fig:numgrowth}).  The warm-beam reduction shifts the effective slope
shallower at the lowest $\gL$ (a systematic of order $0.1$--$0.2$ on the
baseline) and, over the range and parameters scanned, does not approach the
$\gL^{-3/2}$ of an $\Oeff$ substitution.

We therefore adopt the cold-beam reactive growth rate
Eq.~(\ref{eq:BOT_growth_rel}) as the leading baseline, with the warm-kinetic
corrections captured numerically.  In the relativistic generalization only the
beam
response is reduced by the longitudinal mass (the beam plasma frequency becomes
$\omega_b^2=\alpha\,\Oeff^2$, Eq.~\ref{eq:chi_beam_rel}), while the background
Langmuir oscillation remains at the non-relativistic $\omega_{pe}$.  The cubic
resonance $\delta^3=\omega_b^2\,\omega_{pe}/2$ (cf.\ Eq.~\ref{eq:BOT_growth_NR})
therefore gives
\begin{linenomath*}
\begin{equation}
  \gbot^{\rm rel}
    = \frac{\sqrt{3}}{2}\left(\frac{\alpha}{2}\right)^{1/3}
      \Oeff^{2/3}\,\omega_{pe}^{1/3}
    = \frac{\sqrt{3}}{2}\left(\frac{\alpha}{2}\right)^{1/3}
      \frac{\omega_{pe}}{\gL}\,,
  \label{eq:BOT_growth_rel}
\end{equation}
\end{linenomath*}
since $\Oeff^{2/3}\omega_{pe}^{1/3}=\omega_{pe}/\gL$.  The relativistic
suppression of the reactive growth rate is thus $\gL^{-1}$, set by the
longitudinal mass entering as $m_{\rm eff}^{-1/3}=\gL^{-1}$ (not $\Oeff\propto
\gL^{-3/2}$: the background frequency is not relativistically modified).  We
verify this scaling against a direct numerical solution of the full dispersion
relation Eq.~(\ref{eq:BOT_rel}) in Section~\ref{sec:numerical}.
This result holds with $\alpha$ held fixed.
The remainder of this paper addresses what happens when $\alpha$ varies with
$\gL$.


\section{Coupling to the SEP Energy Spectrum: Density Exponent and Limiting Cases}
\label{sec:spectrum}

\subsection{Observational data and processing}
\label{ssec:obs_processing}

Figure~\ref{fig:energy_spectra} uses Wind/3DP SFSP electron
fluxes and Parker Solar Probe (PSP)/IS$\odot$IS EPI-Lo
Channel-E electron fluxes. The Wind spectra are averaged over
the available samples in the daily files for 2021 October 28
and 2022 January 20. The PSP spectra are averaged over
17:00--22:00~UT on 2021 October 28 and 05:00--12:00~UT on
2022 January 20, after taking an arithmetic mean over the
available look directions at each time. Positive, finite
flux samples are retained; the PSP processing additionally
retains flux values below $10^8$ in the supplied product
units. These averages use the supplied fluxes without an
additional background subtraction.

For each energy channel, the plotted error bar is the larger
of the temporal standard deviation divided by the square
root of the number of valid samples and $10\%$ of the mean
flux. The latter is an adopted plotting floor. PSP channel
selection retains energies above $50$~keV, with relative
errors below $0.5$, up to the energy of the minimum mean
flux within $100$--$2000$~keV. This is an empirical channel
selection rule. The spectral index is obtained by an
unweighted least-squares fit of
$\log_{10}J=A-\delta\log_{10}E$ to the retained channels
within the fitting interval, with $E$ expressed in keV.
The quoted uncertainty in $\delta$ is the regression
standard error of the slope, and $R^2$ is the coefficient
of determination in logarithmic space. The plotted flux
error bars are separate from these regression uncertainties.

Figure~\ref{fig:spectrogram} combines Wind/3DP SFSP electron
fluxes with Wind/WAVES TNR Level-2 voltage power spectral
densities for the 2022 January 20 event. To provide an
independent reference for identifying candidate Langmuir-wave
signatures, the local electron plasma frequency is calculated
from the Wind/SWE electron density $n_e(t)$, obtained from
the \texttt{WI\_H5\_SWE} data product, using
\begin{equation}
f_{pe}(t)=\frac{1}{2\pi}
\sqrt{\frac{n_e(t)e^2}{\epsilon_0 m_e}}.
\label{eq:observed_fpe}
\end{equation}
Here, $e$, $\epsilon_0$, and $m_e$ denote the elementary
charge, vacuum permittivity, and electron mass, respectively.
For $n_e$ expressed in $\mathrm{cm}^{-3}$, this becomes
$f_{pe}\,[\mathrm{kHz}]\simeq8.98\sqrt{n_e}$.

The independently estimated $f_{pe}(t)$ is overplotted
on the Wind/WAVES TNR spectrogram to examine the
frequency--time correspondence between the local electron
plasma frequency and the observed narrowband wave-power
enhancements. Spectral enhancements occurring near the
independently estimated plasma frequency are considered
candidate signatures of local Langmuir-wave activity.
Such frequency correspondence provides a physically
motivated identification criterion, although it does not
by itself establish a unique wave-mode identification.

Figure~\ref{fig:energy_spectra} provides the spectral
indices used in the illustrative density-scaling
interpretation, whereas Fig.~\ref{fig:spectrogram}
provides the corresponding particle and wave context.

\subsection{From differential intensity to beam density to selected-particle density}
\label{ssec:nb}

The growth rate depends on the density $n_b$ of the local unstable component,
whereas a spacecraft differential intensity directly determines the density
contained in a selected energy--pitch-angle interval.  We distinguish these
quantities explicitly.  For directional differential intensity
$J(E,\Omega)$, define
\begin{linenomath*}
\begin{equation}
  \frac{dn_{\rm sel}}{dE}
    = \frac{1}{v(E)}
      \int_{\Delta\Omega(E)}J(E,\Omega)\,d\Omega ,
  \label{eq:nb_from_J}
\end{equation}
\end{linenomath*}
where $n_{\rm sel}$ is the density selected by the specified instrumental
energy and pitch-angle interval.  This quantity is not, by itself, evidence
that the selected electrons constitute the drifting component of
Eq.~(\ref{eq:BOT}).  The common isotropic replacement
$\int J\,d\Omega\to4\pi J(E)$ is only a normalization if the pitch-angle shape
is energy independent. In SEP events the anisotropy can vary with time
\citep{cohen2024}, and any energy dependence of the pitch-angle population
participating in the instability contributes to the effective
Lorentz-factor exponent.

\begin{figure*}[tb]
\includegraphics[width=\textwidth]{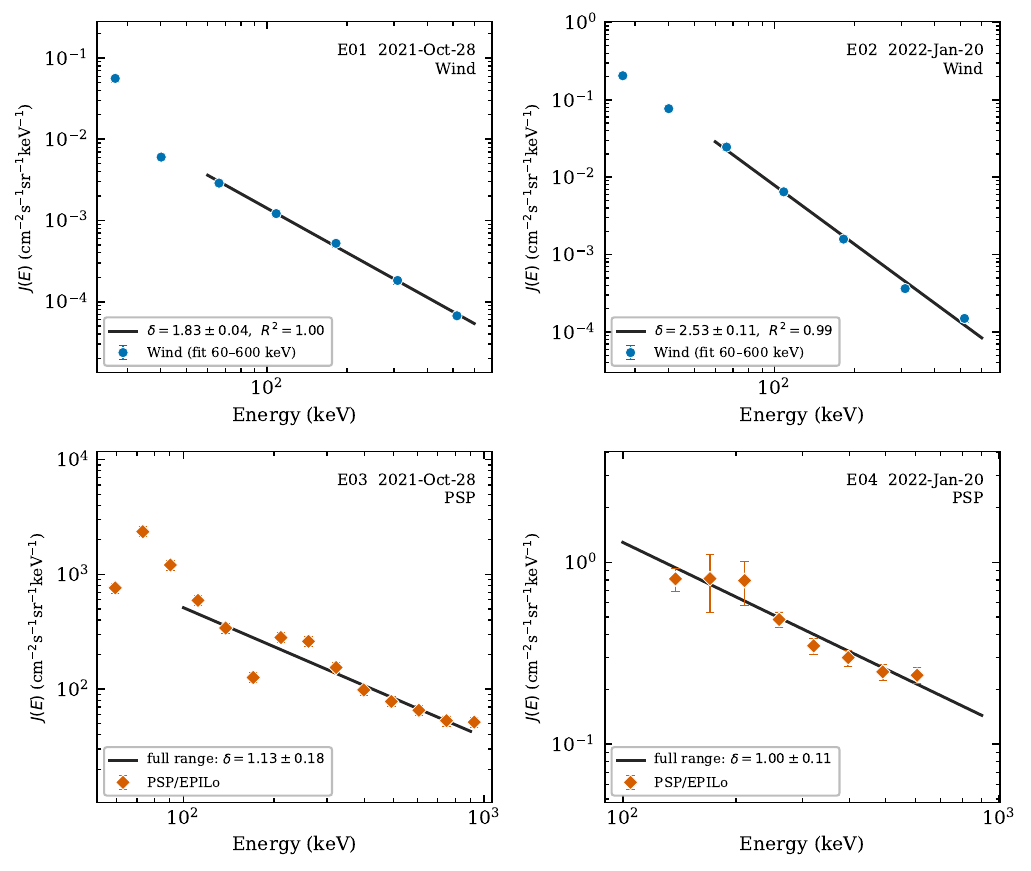}
\caption{\label{fig:energy_spectra}%
  Representative SEP electron energy spectra $J(E)\propto E^{-\delta}$ for the
  events considered in the supporting analysis.  These spectra motivate the
  density-coupling calculation, but the plotted spectral indices are not by
  themselves measurements of the BOT growth-rate slope. Converting the plotted differential intensity into a selected-particle
density requires the velocity factor, pitch-angle integral, and specified
energy interval. Identifying that density with the modeled Maxwellian
beam density requires an additional assumption; these spectra alone
do not determine $n_b$, $v_{0b}$, or $v_{th,b}$.}
\end{figure*}

\begin{figure*}[tb]
\includegraphics[width=0.9\textwidth]{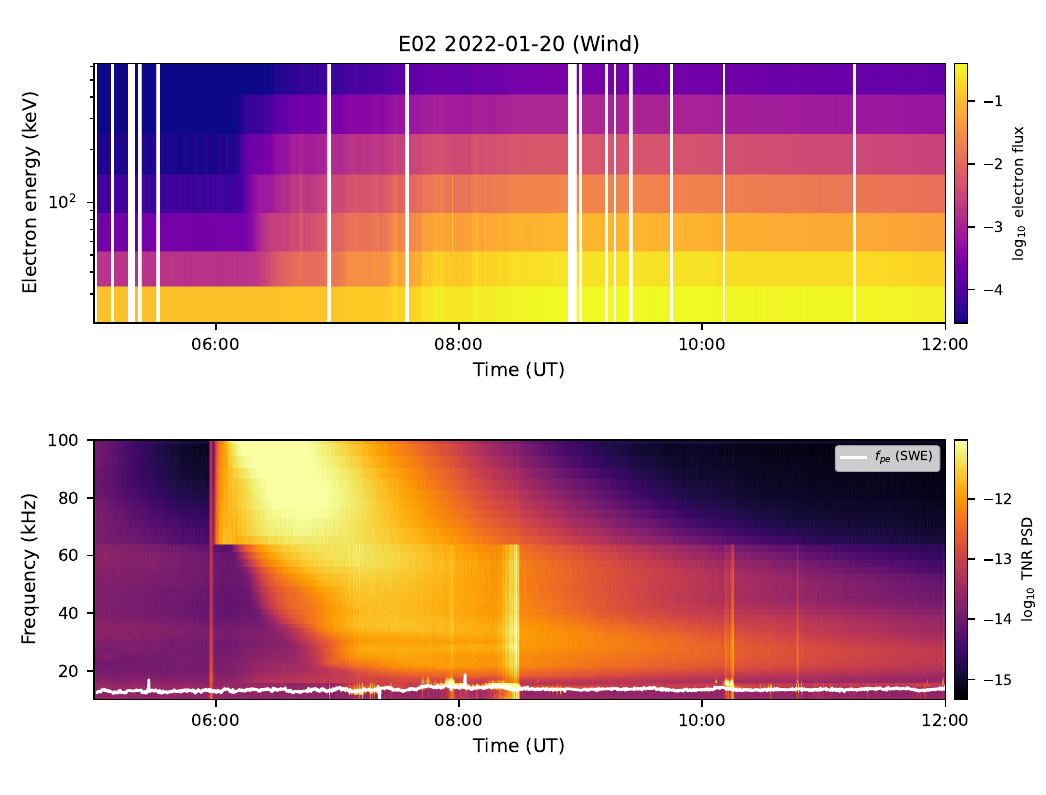}
\caption{\label{fig:spectrogram}%
Wind spacecraft observations on 2022 January 20
(E02; 05:00--12:00~UT). The upper panel shows the
energy-resolved electron flux measured by Wind/3DP SFSP,
while the lower panel presents the Wind/WAVES TNR voltage
power spectral density. The white curve indicates the local
electron plasma frequency $f_{pe}$, independently calculated
from Wind/SWE electron-density measurements. The narrowband
spectral enhancement near 15~kHz occurs close to the estimated
plasma frequency during part of the observation interval,
consistent with candidate local Langmuir-wave activity.
Time axes are expressed in UT for both panels.}
\end{figure*}

Figures~\ref{fig:energy_spectra} and~\ref{fig:spectrogram} summarize the
observational quantities that motivate the spectrum-coupling calculation.
Figure~\ref{fig:energy_spectra} shows the measured SEP electron spectra for
the four representative event--spacecraft combinations.  The fitted spectral
indices span $\delta\simeq1.00$--$2.53$, with the two Wind events giving
$\delta=1.83\pm0.04$ and $2.53\pm0.11$, and the two PSP examples giving
$\delta=1.13\pm0.18$ and $1.00\pm0.11$.  This event-to-event variation
motivates retaining the beam-density exponent $\eta$ explicitly rather than
assuming a single spectral dependence for all events.

Figure~\ref{fig:spectrogram} compares the temporal evolution
of the energetic-electron flux and wave power with the
independently estimated local plasma frequency. For the
2022 January 20 event (E02), the narrowband enhancement
near 15~kHz lies close to the SWE-derived plasma-frequency
range during part of the observation interval. This
frequency correspondence is consistent with possible
local Langmuir-wave activity.

The plasma-frequency overlay therefore serves as an
independent physical reference for examining candidate
wave signatures rather than a fit to the observed spectral
power.

Let the differential intensity be locally approximated by
\begin{linenomath*}
\begin{equation}
  J(E)=J_0\left(\frac{E}{E_0}\right)^{-\delta}.
  \label{eq:spectrum}
\end{equation}
\end{linenomath*}
The selected density in the energy interval considered is
\begin{linenomath*}
\begin{equation}
  n_{\rm sel}(\gamma_b)
    = \int_{\Delta E(\gamma_b)}\frac{1}{v(E)}
      \int_{\Delta\Omega(E)}J(E,\Omega)\,d\Omega\,dE .
  \label{eq:nb_integral}
\end{equation}
\end{linenomath*}
For an illustrative connection to the observed spectrum, we assume
$n_b(\gamma_b)=\xi_b(\gamma_b)n_{\rm sel}(\gamma_b)$, where $\xi_b$
is an unspecified participating fraction. This is an additional
modeling assumption: neither $\xi_b$ nor the identification of the
selected population with a Maxwellian component is established by
the present observations. The growth-rate calculation instead uses
the prescribed density exponent $\eta$; its identification with an
exponent inferred from the SEP spectrum is conditional on this
assumption and the selection prescription below. Any energy dependence
of $\xi_b$ also contributes to $\eta$.
For scaling purposes we parameterize the interval by an exponent $q$:
\begin{linenomath*}
\begin{equation}
  \Delta E(\gamma_b)\propto E^q.
  \label{eq:q_definition}
\end{equation}
\end{linenomath*}
A fixed linear instrumental bin has $q=0$; a fixed fractional or logarithmic bin
has $q=1$; a resonance-selected interval has a model-dependent $q$ because the
selected energy width can depend on the beam temperature, resonance width,
growth rate, and transport history.
For a sufficiently narrow energy interval, we approximate
$n_{\rm sel}\simeq [\int_{\Delta\Omega(E)}J(E,\Omega)\,d\Omega]
\Delta E/v(E)$, evaluating the intensity and velocity at the
representative energy $E$. In the illustrative model mapping, we
identify this energy with $(\gamma_b-1)m_ec^2$; this identification
does not constitute a measurement of the beam drift.
If $\xi_b$ is locally energy independent and the angular factor contributes
an additional local exponent $a$ through
$\int J(E,\Omega)d\Omega\propto E^{-\delta+a}$, the ultrarelativistic beam-density
exponent is
\begin{linenomath*}
\begin{equation}
  n_b(\gamma_b)\propto \gamma_b^{-\eta},
  \qquad
  \eta = \delta-q-a
  \quad (\gamma_b\gg1).
  \label{eq:eta_definition}
\end{equation}
\end{linenomath*}
The simplest fixed-linear, energy-independent-pitch-angle case has $q=a=0$
and, for locally energy-independent $\xi_b$, therefore $\eta=\delta$.  This is
a limiting case, not a universal conversion from a measured SEP spectrum to
the density of the local unstable component.

For mildly relativistic electrons, we retain the exact relations
$E=(\gamma_b-1)m_ec^2$ and $v=c(1-\gamma_b^{-2})^{1/2}$.
Under the narrow-interval approximation above, a local power-law
intensity, an energy-independent angular factor, and locally
energy-independent $\xi_b$ give the conditional density scaling
\begin{linenomath*}
\begin{equation}
  n_b(\gamma_b)\propto
  \frac{(\gamma_b-1)^{q-\delta}}{(1-\gamma_b^{-2})^{1/2}}.
  \label{eq:nb_mr_general}
\end{equation}
\end{linenomath*}
The corresponding local density exponent is
\begin{linenomath*}
\begin{equation}
  \eta_{\rm eff}(\gamma_b)
    \equiv -\frac{d\ln n_b}{d\ln\gamma_b}
    = (\delta-q)\frac{\gamma_b}{\gamma_b-1}
      + \frac{\gamma_b^{-2}}{1-\gamma_b^{-2}}
      \quad (a=0).
  \label{eq:eta_eff}
\end{equation}
\end{linenomath*}
Equation~(\ref{eq:eta_eff}) reduces to $\eta=\delta-q$ only in the
ultrarelativistic limit and shows why inversions performed over
$\gamma_b\sim1.1$--$2.6$ are treatment- and range-dependent.

\subsection{Growth-rate scaling}

The fixed-density relativistic reactive result derived in
Section~\ref{sec:rel_extension} is
\begin{linenomath*}
\begin{equation}
  \Gamma_{\rm BOT}^{\rm rel}
    \propto n_b^{1/3}\,\Omega_{\rm eff}^{2/3}\,\omega_{pe}^{1/3}
    \propto n_b^{1/3}\gamma_b^{-1}.
  \label{eq:growth_density_general}
\end{equation}
\end{linenomath*}
Combining this with $n_b\propto\gamma_b^{-\eta}$ gives the general
ultrarelativistic spectrum-coupled linear growth-rate slope
\begin{linenomath*}
\begin{equation}
  \boxed{\Gamma_{\rm BOT}^{\rm rel}\propto\gamma_b^{-(1+\eta/3)},
  \qquad s_\Gamma=-(1+\eta/3).}
  \label{eq:seff_general}
\end{equation}
\end{linenomath*}
For the fixed-linear, energy-independent-pitch-angle limiting case
($q=a=0$, $\eta=\delta$), this becomes
\begin{linenomath*}
\begin{equation}
  \boxed{s_\Gamma=-\left(1+\frac{\delta}{3}\right).}
  \label{eq:seff}
\end{equation}
\end{linenomath*}
For a fixed fractional interval ($q=1$) the corresponding limiting slope is
$s_\Gamma= -[1+(\delta-1)/3]$, before pitch-angle and resonance-width effects are
included.  The often-quoted $-(1+\delta/3)$ form is therefore a useful limiting
case, not a model-independent prediction.

A measured linear growth-rate slope could be inverted only after the density
prescription has been specified:
\begin{linenomath*}
\begin{equation}
  \eta = 3\left(|s_\Gamma|-1\right),
  \qquad
  \delta = q+a+3\left(|s_\Gamma|-1\right)
  \quad (\gamma_b\gg1).
  \label{eq:delta_inv_general}
\end{equation}
\end{linenomath*}
This equation should not be applied directly to a spacecraft PSD slope.
The latter requires a wave-kinetic forward model.
A schematic representation is
\begin{linenomath*}
\begin{equation}
  {\rm PSD}\propto \frac{\left(\Gamma_{\rm BOT}\right)^m}{\Gamma_{\rm damp}}
  \times {\cal S}_{\rm sat}\times {\cal T}_{\rm int},
  \label{eq:psd_growth}
\end{equation}
\end{linenomath*}
Here, $\Gamma_{\rm damp}$ represents damping of the excited waves,
$T_{\rm int}$ represents the finite time over which the beam can amplify
them, and $S_{\rm sat}$ accounts schematically for quasilinear and nonlinear
saturation.  Since $\Gamma_{\rm BOT}$ is the linear growth rate of the wave
amplitude, stronger net growth generally produces larger wave power, whereas
damping, finite interaction time, and saturation limit that amplification.
The exponent $m$ therefore represents the non-universal mapping between the
linear growth rate and the measured PSD.  Equation~(\ref{eq:psd_growth}) is intended only as
a schematic representation of these effects and is not used quantitatively
in the present calculation. 

Consequently, the present theory predicts how the linear growth rate
changes with the beam-density exponent; it does not by itself predict the
observed wave-power slope.
\section{Numerical Solutions of the Relativistic BOT Dispersion Relation}
\label{sec:numerical}

\subsection{Method}

We solve Eq.~(\ref{eq:BOT_rel}) for the complex frequency
$\omega=\omega_r+i\Gamma$ as a function of real wavenumber $k$, scanning $k$
over $kv_{0b}/\omega_{pe}\in[0.85,1.15]$ (120 points) about the cold-beam BOT
resonance $kv_{0b}=\omega_{pe}(1+\alpha/2)^{1/3}$ \citep{krall1973} and
retaining the maximum growth rate $\max_k\,\Im[\omega(k)]$ at each $\gamma_b$.
The Z-function $Z(\zeta)$ is evaluated using the Faddeeva implementation in
SciPy \citep{scipy2020}, accurate to $\sim10^{-15}$ relative error.

The complex-frequency plane is scanned over
$\omega_r/\omega_{pe}\in[0.90,1.10]$ and
$\Gamma/\omega_{pe}\in[0,0.08]$ on a $600\times300$ uniform grid.
Each grid point serves as a starting value for a Newton--Raphson root-finder
with convergence criterion $|\varepsilon(k,\omega)|<10^{-10}$.
Physical roots are identified by (i)~$\Im(\omega)>0$, (ii)~continuity in
$\gL$ (roots tracked by proximity to the solution at the previous $\gL$ step),
and (iii)~consistency with the cold-beam analytic eigenfrequency.
To verify that the scan box is not missing roots or capturing spurious ones,
we repeated the scan over an enlarged domain
$\omega_r/\omega_{pe}\in[0.80,1.20]$, $\Gamma/\omega_{pe}\in[0,0.12]$
and found no additional physical roots; all roots satisfying criteria (i)--(iii)
converged to the same solution to within $10^{-8}$.
We also verified insensitivity to the grid resolution by comparing the
$600\times300$ grid against a $1200\times600$ grid; the extracted growth rate
changed by less than $0.01\%$.
For the numerical scaling tests we adopt the fiducial model parameters
$\alpha=3\times10^{-4}$, $v_{th,e}=0.015c$, and
$v_{th,b}/v_{0b}=0.03$; these are numerical inputs to the reduced
dispersion model rather than event-specific observational estimates.

Given that $|\zetabR|\sim1$--$5$ over the SEP Lorentz-factor range
(Section~\ref{ssec:reactive}), the modeled SEP beams are marginally reactive and the
numerical solution supplies the necessary full warm-kinetic evaluation.  The
cold-beam reactive formula Eq.~(\ref{eq:BOT_growth_rel}) is recovered to
$\lesssim2\%$ only at the highest $\gL$ and smallest thermal spread (where
$|\zetabR|\gtrsim4$); at lower $\gL$ the warm-beam reduction reaches
$\sim10$--$20\%$ (Section~\ref{ssec:numgrowth}).  The numerical calculation
therefore provides the warm-kinetic growth rate across the observed range and
demonstrates that the dispersion relation is free of spurious roots.

\subsection{The marginal reactive regime}

\begin{figure}[h!]
\includegraphics[width=\columnwidth]{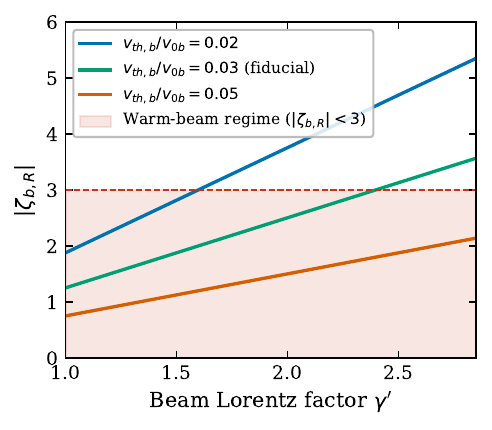}
\caption{\label{fig:zeta_check}%
  Z-function argument $|\zetabR|$ as a function of beam Lorentz factor
  $\gamma'$, computed from Eq.~(\ref{eq:zeta_estimate}) for three values of the
  beam thermal spread (blue: 0.02; green: 0.03, fiducial; orange: 0.05).
  $|\zetabR|\propto\gamma'$, and the shaded region ($|\zetabR|<3$) marks the
  approximate asymptotic-validity threshold (heuristic, since the growing root
  is complex) below which the cold-beam asymptotic expansion loses accuracy.
  For the
  fiducial beam $|\zetabR|\approx1.4$ at $\gamma'=1.1$ and $\approx3.1$ at
  $\gamma'=2.5$: the SEP beams are in a marginal reactive regime
  ($|\zetabR|\sim1$--$5$), so the full warm-kinetic dispersion relation is
  solved numerically (Section~\ref{ssec:numgrowth}).}
\end{figure}

Fig.~\ref{fig:zeta_check} shows $|\zetabR|$ as a function of $\gL$ for three
representative values of $v_{th,b}/v_{0b}$ (0.02, 0.03, 0.05), computed from
Eq.~(\ref{eq:zeta_estimate}); $|\zetabR|$ rises linearly with $\gL$.
For the fiducial case ($v_{th,b}/v_{0b}=0.03$): $|\zetabR|\approx1.4$ at
$\gL=1.1$ and $\approx3.1$ at $\gL=2.5$, crossing the approximate
asymptotic-validity threshold $|\zetabR|\approx3$ only at $\gL\approx2.4$.  The
hardest beam ($v_{th,b}/v_{0b}=0.02$) crosses it at $\gL\approx1.6$, while the
softest (0.05) stays below it throughout.  This threshold is heuristic: because
the growing root is complex, the accuracy of the large-argument expansion
depends on the phase of $\zetabR$ and not on $|\zetabR|$ alone, so $|\zetabR|=3$
indicates only the approximate onset of asymptotic accuracy rather than a sharp
regime boundary.  The modeled beams are therefore marginally reactive across the
observed range, and the cold-beam scaling is only a leading approximation,
supplemented by the numerical solution.

\subsection{Effective slope: density-exponent interpretation}

The compact slope $s_\Gamma=-(1+\delta/3)$ is the fixed-linear-bin,
energy-independent-pitch-angle, energy-independent-participation limit of the more general relation
$s_\Gamma=-(1+\eta/3)$ (Eq.~\ref{eq:seff_general}).  Over the
mildly relativistic range the exact density exponent is local and depends on
$\gamma_b$ (Eq.~\ref{eq:eta_eff}); a single fitted slope is therefore tied to
the selected Lorentz-factor range.  The numerical tests below first verify the
underlying fixed-density $\gamma_b^{-1}$ factor and then check the scaling when
$\alpha$ is allowed to vary as a prescribed density exponent.

\subsection{Numerical confirmation of the reactive growth rate}
\label{ssec:numgrowth}

\begin{figure}[h!]
\includegraphics[width=\columnwidth]{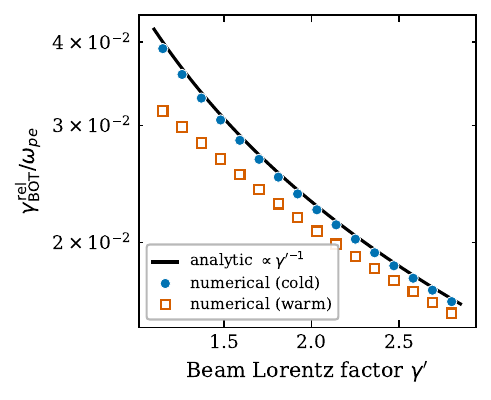}
\caption{\label{fig:numgrowth}%
  Relativistic reactive BOT growth rate $\gbot^{\rm rel}$ (normalized to
  $\omega_{pe}$) versus beam Lorentz factor $\gL$, fixed-density baseline.
  Solid line: analytic reactive
  formula $(\sqrt3/2)(\alpha/2)^{1/3}\omega_{pe}/\gL\propto\gL^{-1}$
  (Eq.~\ref{eq:BOT_growth_rel}).  Points: numerical solution of the full
  dispersion relation Eq.~(\ref{eq:BOT_rel}), cold-beam limit (filled) and warm
  beam (open), with fiducial parameters $\alpha=3\times10^{-4}$,
  $v_{th,e}=0.015c$, $v_{th,b}/v_{0b}=0.03$ (Section~\ref{sec:numerical}).
  A power-law fit over $\gL\in[1.2,2.8]$ gives an exponent of $-0.99$ (cold)
  and $\approx-0.80$ (warm; range-sensitive, since the warm-beam reduction is
  largest at the lowest $\gL$ in the fit window).  The cold rate follows
  $\gL^{-1}$ to $\lesssim2\%$ for
  $\gL\gtrsim2$; the warm-beam correction shifts the rate shallower at low $\gL$
  (largest where $|\zetabR|$ is smallest) and converges onto $\gL^{-1}$ as
  $\gL$ rises.}
\end{figure}

To verify the $\gL^{-1}$ scaling of Eq.~(\ref{eq:BOT_growth_rel}), we solve the
full dispersion relation Eq.~(\ref{eq:BOT_rel}) numerically for the complex
frequency, scanning the wavenumber for the maximum growth rate at each $\gL$.
Fig.~\ref{fig:numgrowth} compares the numerically extracted rate with the
analytic reactive formula
$\gbot^{\rm rel}=(\sqrt3/2)(\alpha/2)^{1/3}\,\omega_{pe}/\gL$.  The cold-beam
numerical solution matches the analytic $\gL^{-1}$ law to $\lesssim2\%$ for
$\gL\gtrsim2$, and a power-law fit to the numerical rate over $\gL\in[1.2,2.8]$
gives an exponent of $-0.99$ (cold) and $\approx-0.8$ (warm, range-sensitive
because the mild warm-beam reduction is largest at low $\gL$).  A naive
identification $\gbot^{\rm rel}\propto\Oeff$ would instead give $\gL^{-3/2}$;
the numerical exponent ($\approx-1$, not $-3/2$) disfavors it, the two scalings
differing by $\sim50\%$ at $\gL=2.5$.
This calculation holds the beam density fixed and therefore tests only the
relativistic $\gL^{-1}$ factor; the spectrum-coupled exponent is verified
directly in Section~\ref{ssec:spectrum_coupled}.

\subsection{Spectrum-coupled numerical test}
\label{ssec:spectrum_coupled}

The fixed-density calculation above verifies only the relativistic
$\gamma_b^{-1}$ factor.  To test the density-coupled scaling itself, we let the
beam density vary as
\begin{linenomath*}
\begin{equation}
  \alpha(\gamma_b)=\alpha_0\left(\frac{\gamma_b}{\gamma_{b,{\rm ref}}}\right)^{-\eta}
\end{equation}
\end{linenomath*}
with $\gamma_{b,{\rm ref}}=1.5$ and $\alpha_0=3\times10^{-4}$, and solve the
reduced warm-beam dispersion relation Eq.~(\ref{eq:BOT_rel}) for
$\max_k\,\Im[\omega(k)]$ at each $\gamma_b$.  The fitted exponent of
$\Gamma_{\rm BOT}^{\rm rel}(\gamma_b)$ is then compared with the analytic
expectation $-(1+\eta/3)$.  A second run uses the exact mildly relativistic
fixed-linear-bin expression, Eq.~(\ref{eq:nb_mr_general}) with $q=0$, to show the
size of the finite-$\gamma_b$ correction.

\begin{figure}[h!]
\includegraphics[width=\columnwidth]{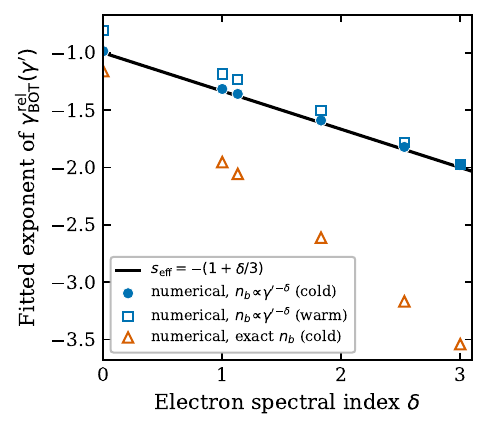}
\caption{\label{fig:spectrum_coupled}%
  Spectrum-coupled numerical test.  Points show the fitted exponent of the
  maximum BOT growth rate obtained by solving Eq.~(\ref{eq:BOT_rel}) while the
  beam density is varied with Lorentz factor, fit over $\gamma_b\in[1.2,2.8]$
  with $\gamma_{b,\rm ref}=1.5$, $\alpha_0=3\times10^{-4}$, and the fiducial
  $v_{th,e}$ and $v_{th,b}/v_{0b}$ of Section~\ref{sec:numerical}.  The solid
  curve is the analytic limiting relation $s_\Gamma=-(1+\eta/3)$; in the
  fixed-linear-bin case with energy-independent participation} $\eta=\delta$.  The cold-beam points track this curve
  to $\lesssim0.03$ over $\eta=0$--$3$; warm-beam corrections are modestly
  shallower, while the exact mildly relativistic density prescription is
  steeper over the same finite $\gamma_b$ range.
\end{figure}

The results are shown in Fig.~\ref{fig:spectrum_coupled}.  With the simple
ultrarelativistic prescription $n_b\propto\gamma_b^{-\eta}$ and the same
$\gamma_b\in[1.2,2.8]$ fit range and fiducial parameters as
Section~\ref{ssec:numgrowth}, the cold-beam fitted exponents track $-(1+\eta/3)$
to $\lesssim0.03$ over $\eta=0$--$3$.  The warm-beam points are slightly
shallower because the finite resonance width reduces the growth rate most
strongly at the lowest Lorentz factors.
Using the exact fixed-linear-bin density gives systematically steeper fitted
exponents over the same finite range, as expected from Eq.~(\ref{eq:eta_eff}).
The numerical result therefore checks the algebraic density-coupling relation
against the dispersion solver under matched, stated inputs; it does not by
itself test the motivating wave-power trend, which cannot be interpreted
without also specifying the density prescription and a growth-to-PSD forward
model (Eq.~\ref{eq:psd_growth}).

\section{Conditional Observational Tests}
\label{sec:predictions}

The theory above makes a falsifiable statement only after the growth-rate metric,
energy interval, pitch-angle selection, and density conversion have been fixed.
The following tests are therefore conditional tests of the spectrum-coupled
linear BOT model, not direct predictions for raw wave PSD.

\paragraph{Test 1: matched growth-slope--density-exponent trend.}
For a set of events analysed with the same energy-bin prescription and the same
wave-growth estimator, the fitted linear growth-rate slope should become more
negative as the effective density exponent $\eta$ increases:
\begin{linenomath*}
\begin{equation}
  s_\Gamma = -\left(1+\frac{\eta}{3}\right)
  \quad (\gamma_b\gg1).
  \label{eq:pred1}
\end{equation}
\end{linenomath*}
Under the assumed density mapping, fixed narrow
linear energy intervals with energy-independent participating
fraction $\xi_b$ and pitch-angle conversion give $\eta\simeq\delta$,
so the slope should track $-(1+\delta/3)$.  For fixed fractional intervals or
resonance-selected intervals, the comparison must use the corresponding
$\eta$, not the raw spectral index alone.

\begin{table}[tb]
\centering
\caption{\label{tab:events}%
  Illustrative slopes for the fixed-linear-bin ultrarelativistic limit,
  $s_\Gamma=-(1+\delta/3)$.  These are not per-event measured growth-rate slopes;
  they show the scale of the theoretical dependence if $\eta=\delta$, including an energy-independent participating fraction. Quoted $s_\Gamma$ uncertainties are the statistical $\delta$ uncertainties
  propagated through $ds_\Gamma/d\delta=-1/3$ (Eq.~\ref{eq:seff}) and include
  no other source of error: they do not include the band-definition exponent
  $q$, the pitch-angle exponent $a$, or the mildly relativistic correction of
  Appendix~\ref{app:nb_scaling}, none of which is constrained by the spectral
  fit alone.}
\begin{tabular}{llccr}
\toprule
Event & Instrument & Fit range & $\delta$ & illustrative $s_\Gamma$ \\
\midrule
E01 & Wind/3DP\,SFSP   & 60--600\,keV  & $1.83\pm0.04$ & $-1.61\pm0.01$ \\
E02 & Wind/3DP\,SFSP   & 60--600\,keV  & $2.53\pm0.11$ & $-1.84\pm0.04$ \\
E03 & PSP/EPILo\,ChanE & 100--900\,keV & $1.13\pm0.18$ & $-1.38\pm0.06$ \\
E04 & PSP/EPILo\,ChanE & 100--606\,keV & $1.00\pm0.11$ & $-1.33\pm0.04$ \\
\bottomrule
\end{tabular}
\end{table}

\paragraph{Test 2: forward model from growth to wave power.}
A direct comparison with spacecraft wave PSD should propagate the computed
$\Gamma_{\rm BOT}(E,t)$ through damping, interaction time, quasi-linear
relaxation, and saturation.  If this forward model maps growth to PSD with an
approximately event-independent exponent, the PSD slope should preserve the
ordering with $\eta$.  If the ordering is erased or reversed, the spectrum-coupled
linear model is not the dominant explanation for the observed wave-power trend.

\paragraph{Test 3: fair comparison with truncation models.}
The truncation mechanism should be evaluated using the same injected spectrum,
pitch-angle distribution, transport prescription, and wave-power metric.  A
truncation model \citep{kontar2001dynamics, ergun1998} can acquire spectral-index dependence through the evolving
cutoff and cannot be dismissed by assuming fixed cutoff parameters.  The useful
discriminant is therefore not whether one model can reproduce one aggregate
slope, but whether matched event samples show the density-exponent trend of
Eq.~(\ref{eq:pred1}).

\paragraph{Test 4: hard-spectrum events.}
Events for which the effective density exponent is small, $\eta\simeq0$, should
approach the fixed-density relativistic result $s_\Gamma\simeq-1$ in the linear
growth rate.  This is the cleanest limit because it removes most of the spectral
steepening and tests the longitudinal-mass scaling directly.

\paragraph{Test 5: radial and instrumental consistency.}
For the same event, the inferred $\eta$ and $s_\Gamma$ should be compared across
instruments only after applying the same energy interval and pitch-angle
selection.  Differences between Wind, Solar Orbiter, STEREO-A, and PSP can then
be interpreted as transport or local-plasma effects rather than as contradictions
of the density-coupling model.

\section{Discussion}
\label{sec:discussion}

\subsection{What the model establishes}

The fixed-density part of the calculation establishes that the relativistic
reactive BOT growth rate scales as $\gamma_b^{-1}$ in the cold limit.  This
follows because the beam susceptibility is reduced by the longitudinal mass,
whereas the background Langmuir oscillation remains at $\omega_{pe}$.
The numerical solution of the reduced $Z$-function dispersion relation verifies
this scaling in the cold-beam limit and shows that finite beam temperature makes
the slope shallower over the parameters tested.  It does not push the result
toward a $\gamma_b^{-3/2}$ scaling.

The spectrum-coupled part establishes a second, independent point: if the beam
density sampled at Lorentz factor $\gamma_b$ varies as
$n_b\propto\gamma_b^{-\eta}$, then the linear growth rate varies as
$\Gamma_{\rm BOT}\propto\gamma_b^{-(1+\eta/3)}$ in the ultrarelativistic limit.
The exponent $\eta$ is not automatically the published SEP spectral index.  It
contains the spectral slope, the velocity conversion, the energy-bin definition,
the pitch-angle integral, and, in a resonance-selected description, the width of
the resonant part of the distribution.

\subsection{What the model does not establish}

The model does not turn a measured wave PSD slope into a unique SEP spectral
index.  Such an inversion would require a forward model for wave growth,
damping, finite interaction time, quasi-linear relaxation, nonlinear saturation,
and the observing instrument's energy and pitch-angle response.  It would also
need to show how the local BOT bump or truncation is produced from the transported
SEP distribution.  Without those ingredients, a wave-power trend can be used as
motivation but not as a direct measurement of $s_\Gamma$.

The model also does not prove that a drifting Gaussian beam is the unique correct
unstable distribution.  Equation~(\ref{eq:BOT}) is a local analytic proxy.  A
truncated distribution, plateau, or transport-derived beam can have a different
velocity gradient and a different mapping between the measured energy spectrum
and the linear growth rate.  For this reason, the comparison with truncation
models must be performed with matched input spectra and matched observables.

\subsection{Band definition and mildly relativistic effects}

A major systematic is the conversion from differential intensity to the density
participating in the instability.  Fixed linear energy bins, fixed fractional
bins, and resonance-selected intervals produce different density exponents.
In the mildly relativistic range, Eq.~(\ref{eq:eta_eff}) shows that the kinetic
energy and velocity factors can steepen the density relative to the simple
ultrarelativistic power law.  Therefore, even a genuine growth-rate slope should
not be inverted with $\delta=3(|s_\Gamma|-1)$ unless the interval is fixed,
linear, ultrarelativistic, and pitch-angle independent.

\subsection{Relation to alternative mechanisms}

Warm-beam corrections, damping, nonlinear saturation \citep{robinson1997,thejappa2012}, and truncation can all
modify the wave-power trend. Warm-beam corrections in the reduced calculation
primarily shift the fixed-density baseline and are strongest where
$|\zeta_{b,R}|$ is smallest.  Truncation models emphasize the leading-edge
velocity-space gradient rather than the integral beam density.  They should be
compared against the present model using the same source spectrum, transport
history, and wave-power diagnostic.  The best discriminator is an event-by-event
matched test of whether the inferred linear growth-rate slope follows the
effective density exponent.

\subsection{Limitations}

The main limitations are: (i) the reduced relativistic susceptibility is not a
full momentum-space relativistic kinetic calculation; (ii) the unstable beam is
represented by a local drifting Gaussian; (iii) identifying the selected-particle density with the density of a local
unstable component requires an energy- and pitch-angle-resolved distribution
or a transport model; (iv) the exact
mildly relativistic mapping is range dependent; and (v) the connection from
linear growth to observed PSD is left as a forward-modeling problem.  These
limitations do not invalidate the algebraic density-coupling result, but they do
limit the observational claims that should be attached to it.

\section{Conclusions}
\label{sec:conclusions}

We have revised the SEP BOT scaling argument into a conservative theory result.
For fixed beam density, the cold relativistic reactive BOT growth rate scales as
$\Gamma_{\rm BOT}\propto\gamma_b^{-1}$ because the beam response is reduced by the
longitudinal-mass factor while the background Langmuir frequency remains at
$\omega_{pe}$.  A reduced warm-beam $Z$-function dispersion calculation confirms
this fixed-density cold scaling and shows finite-temperature corrections that are
moderate and range dependent.

When the density of the unstable beam varies with energy, the growth-rate slope
acquires an additional spectral factor.  Writing
$n_b(\gamma_b)\propto\gamma_b^{-\eta}$ gives
\begin{linenomath*}
\begin{equation*}
  \Gamma_{\rm BOT}\propto\gamma_b^{-(1+\eta/3)}.
\end{equation*}
\end{linenomath*}
Under the assumed density mapping, the special case $\eta=\delta$
follows for a fixed narrow linear energy interval with energy-independent
pitch-angle conversion and participating fraction in the
ultrarelativistic limit.
Other energy intervals, anisotropy, spectral curvature, and resonance selection
alter $\eta$ and therefore alter the slope.

For the prescribed drifting-Maxwellian beam family, a steeper density
decline with Lorentz factor produces stronger suppression of linear
growth in the cold reactive limit. The SEP spectra provide observational
motivation, with their connection to the modeled beam density specified
through explicit selection and participation assumptions. Event-specific
application requires independently constrained beam parameters and a
forward model connecting linear growth to measured wave power.
\appendix

\section{Z-function limits and cold-beam recovery}
\label{app:z_limits}

For $|\zeta|\gg 1$ the asymptotic expansion of the plasma dispersion function
gives
\begin{linenomath*}
\begin{equation}
  Z'(\zeta)
    = \frac{1}{\zeta^2}\left(1 + \frac{3}{2\zeta^2} + \cdots\right)
      - 2i\sqrt{\pi}\,\zeta\,e^{-\zeta^2}\,.
  \label{eq:Zp_asymp}
\end{equation}
\end{linenomath*}
This expansion requires $|\zetabR|\gg1$; with
Eq.~(\ref{eq:zeta_estimate}), $|\zetabR|\sim1$--$5$ across the observed
Lorentz-factor range, so the SEP beams sit at the boundary of the
asymptotic regime rather than firmly within it.
Retaining only the $1/\zeta^2$ term and substituting into
Eq.~(\ref{eq:BOT_rel}):
\begin{linenomath*}
\begin{equation*}
  \frac{\alpha\,\Oeff^2}{2k^2\VthR^2}\,\frac{1}{\zetabR^2}
  = \frac{\alpha\,\Oeff^2}{(\omega-kv_{0b})^2}\,,
\end{equation*}
\end{linenomath*}
recovering the reactive beam susceptibility.
The next correction is of order $3/(2|\zetabR|^{2})$, ranging from $\approx6\%$
at the highest $\gL$ (where $|\zetabR|\approx5$) to order unity at the lowest
$\gL$ where the expansion ceases to be applicable; the full Z-function is
therefore solved numerically (Section~\ref{ssec:numgrowth}).
The imaginary (Landau-damping) term is $\sim2|\zetabR|e^{-|\zetabR|^2}$,
which is less than $10^{-3}$ for $|\zetabR|\geq 3$ and contributes negligibly
for the bulk of the observed Lorentz-factor range.

\section{Relativistic mapping between source index and density exponent}
\label{app:nb_scaling}

For a local power-law spectrum, an energy interval scaling as $\Delta E\propto
E^q$, and no additional energy-dependent pitch-angle factor, and locally energy-independent $\xi_b$, the density entering
the instability is
\begin{linenomath*}
\begin{equation}
  n_b(\gamma_b)\propto
  \frac{(\gamma_b-1)^{q-\delta}}{(1-\gamma_b^{-2})^{1/2}}.
  \label{eq:nb_exact_app}
\end{equation}
\end{linenomath*}
Its local logarithmic slope is
\begin{linenomath*}
\begin{equation}
  \frac{d\ln n_b}{d\ln\gamma_b}
    = (q-\delta)\frac{\gamma_b}{\gamma_b-1}
      - \frac{\gamma_b^{-2}}{1-\gamma_b^{-2}},
  \label{eq:nb_localslope}
\end{equation}
\end{linenomath*}
and the corresponding effective density exponent is
\begin{linenomath*}
\begin{equation}
  \eta_{\rm eff}(\gamma_b)
    = -\frac{d\ln n_b}{d\ln\gamma_b}
    = (\delta-q)\frac{\gamma_b}{\gamma_b-1}
      + \frac{\gamma_b^{-2}}{1-\gamma_b^{-2}}.
  \label{eq:eta_eff_app}
\end{equation}
\end{linenomath*}
Only when $\gamma_b\gg1$ does this reduce to $\eta=\delta-q$.  Thus the fixed
linear interval gives $\eta=\delta$, whereas a fixed fractional interval gives
$\eta=\delta-1$ in the ultrarelativistic limit.  Over mildly relativistic ranges,
any single fitted slope is an average over Eq.~(\ref{eq:eta_eff_app}) and depends
on the selected Lorentz-factor interval.

The growth-rate slope corresponding to the local exponent is
\begin{linenomath*}
\begin{equation}
  s_\Gamma(\gamma_b) = -1 - \frac{\eta_{\rm eff}(\gamma_b)}{3}.
\end{equation}
\end{linenomath*}
This is the equation that should be used when comparing to a modeled linear
growth-rate slope over a finite, mildly relativistic energy range.

\section*{Open Research Section}
\paragraph{Data availability.}
This study uses publicly available in-situ measurements. Wind/3DP,
Wind/WAVES, and Wind/SWE electron-density data
(\texttt{WI\_H5\_SWE}) data are available from NASA's Space Physics Data Facility
(CDAWeb, \url{https://cdaweb.gsfc.nasa.gov}); Parker Solar Probe IS$\odot$IS/EPILo
data are available from the IS$\odot$IS data archive
(\url{https://spp-isois.sr.unh.edu}) and CDAWeb. The processed data underlying
the figures will be deposited alongside the code and parameter file described
below rather than held only on request.

\paragraph{Reproducibility statement.}
The exact numerical procedure needed to reproduce every fitted number in this
paper is stated in the main text rather than deferred to this paragraph: the
wavenumber and complex-frequency scan ranges, grid resolution
($600\times300$, cross-checked against $1200\times600$ to $<0.01\%$),
Newton--Raphson convergence tolerance ($|\varepsilon(k,\omega)|<10^{-10}$),
root-selection criteria, and the enlarged-domain convergence check are given
in Section~\ref{sec:numerical}; the fiducial parameter values
($\alpha=3\times10^{-4}$, $v_{th,e}=0.015c$, $v_{th,b}/v_{0b}=0.03$,
$\gamma_{b,\rm ref}=1.5$) are given in Sections~\ref{sec:numerical} and
\ref{ssec:spectrum_coupled}; and the fit ranges and uncertainty-propagation
method for every quoted exponent are given in Table~\ref{tab:events} and the
captions of Figs.~\ref{fig:numgrowth}--\ref{fig:spectrum_coupled}.
The dispersion-solver and figure-generation scripts (Python~3.x; the
Z-function evaluated with the SciPy Faddeeva implementation,
\citep{scipy2020}) are available from the corresponding author upon
reasonable request.

\section*{Acknowledgments}
We acknowledge the use of data from the Wind and Parker Solar Probe missions,
and thank the Wind/3DP, Wind/WAVES, Wind/SWE, and PSP/IS$\odot$IS instrument teams.

\bibliographystyle{raa}
\bibliography{ms2026-0473}

@article{lavasa2026multi,
  title={Multi-spacecraft constraints on relativistic solar energetic particle transport in the widespread 28 October 2021 event},
  author={Lavasa, E and Lang, JT and Papaioannou, A and Strauss, RD and Mallios, SA and Hillaris, A and Kouloumvakos, A and Anastasiadis, A and Daglis, IA},
  journal= {Astronomy \& Astrophysics},
  volume = {707},
  pages={14},
  year={2026},
  publisher={EDP Sciences}
}

@article{kouloumvakos2024multi,
  title={The multi-spacecraft high-energy solar particle event of 28 October 2021},
  author={Kouloumvakos, A and Papaioannou, A and Waterfall, COG and Dalla, Silvia and Vainio, R and Mason, GM and Heber, B and K{\"u}hl, P and Allen, RC and Cohen, CMS and others},
  journal={Astronomy \& Astrophysics},
  volume={682},
  pages={A106},
  year={2024},
  publisher={EDP Sciences}
}

@article{bret2009weibel,
  title={Weibel, two-stream, filamentation, oblique, bell, buneman... which one grows faster?},
  author={Bret, A},
  journal={The Astrophysical Journal},
  volume={699},
  number={2},
  pages={990--1003},
  year={2009},
  publisher={The American Astronomical Society}
}

@book{gary1993,
  title={Theory of space plasma microinstabilities},
  author={Gary, S Peter},
  number={7},
  year={1993},
  publisher={Cambridge university press}
}

@article{krall1973,
  title={Principles of plasma physics},
  author={Krall, Nicholas A and Trivelpiece, Alvin W and Gross, Robert A},
  journal={American Journal of Physics},
  volume={41},
  number={12},
  pages={1380--1381},
  year={1973},
  publisher={American Association of Physics Teachers}
}

@article{krucker1999origin,
  title={On the origin of impulsive electron events observed at 1 AU},
  author={Krucker, S{\"a}m and Larson, Davin E and Lin, Robert P and Thompson, Barbara J},
  journal={The Astrophysical Journal},
  volume={519},
  number={2},
  pages={864--875},
  year={1999}
}

@article{kollhoff2021first,
  title={The first widespread solar energetic particle event observed by Solar Orbiter on 2020 November 29},
  author={Kollhoff, Alexander and Kouloumvakos, Athanasios and Lario, David and Dresing, Nina and Gomez-Herrero, Raul and Rodriguez-Garcia, Laura and Malandraki, OE and Richardson, Ian G and Posner, A and Klein, K-L and others},
  journal={Astronomy \& Astrophysics},
  volume={656},
  pages={A20},
  year={2021},
  publisher={EDP sciences}
}

@article{robinson1997,
  author    = {Robinson, P. A.},
  title     = {Nonlinear wave collapse and strong turbulence},
  journal   = {Reviews of Modern Physics},
  volume    = {69},
  number    = {2},
  pages     = {507--574},
  year      = {1997},
  publisher = {APS}
}

@article{scipy2020,
  title={SciPy 1.0: fundamental algorithms for scientific computing in Python},
  author={Virtanen, Pauli and Gommers, Ralf and Oliphant, Travis E and Haberland, Matt and Reddy, Tyler and Cournapeau, David and Burovski, Evgeni and Peterson, Pearu and Weckesser, Warren and Bright, Jonathan and others},
  journal={Nature methods},
  volume={17},
  number={3},
  pages={261--272},
  year={2020},
  publisher={Nature Publishing Group US New York}
}

@book{reames2021solar,
  title={Solar energetic particles: a modern primer on understanding sources, acceleration and propagation},
  author={Reames, Donald V},
  year={2021},
  publisher={Springer}
}

@article{reames2022,
  title={Solar energetic particles: spatial extent and implications of the H and He abundances},
  author={Reames, Donald V},
  journal={Space Science Reviews},
  volume={218},
  number={6},
  pages={48},
  year={2022},
  publisher={Springer}
}

@article{reames2023,
  title={How do shock waves define the space-time structure of gradual solar energetic particle events?},
  author={Reames, Donald V},
  journal={Space Science Reviews},
  volume={219},
  number={1},
  pages={14},
  year={2023},
  publisher={Springer}
}

@inproceedings{kiepenheuer195765,
  title={On the mechanism of solar outbursts},
  author={Kiepenheuer, KO},
  booktitle={Symposium-International Astronomical Union},
  volume={4},
  pages={345--353},
  year={1957},
  organization={Cambridge University Press}
}

@article{drummond1962,
  author  = {Drummond, W. E. and Pines, D.},
  title   = {Nonlinear stability of plasma oscillations},
  journal = {Nuclear Fusion Supplement},
  volume  = {3},
  pages   = {1049--1057},
  year    = {1962}
}

@article{vedenov1962,
  title={Quasi-linear plasma theory (theory of a weakly turbulent plasma)},
  author={Vedenov, AA},
  journal={Journal of Nuclear Energy. Part C, Plasma Physics, Accelerators, Thermonuclear Research},
  volume={5},
  number={3},
  pages={169--186},
  year={1963}
}

@inproceedings{sturrock1964,
  title={Type III solar radio bursts},
  author={Sturrock, PETER A},
  booktitle={The Physics of Solar Flares, Proceedings of the AAS-NASA Symposium held 28-30 October, 1963 at the Goddard Space Flight Center, Greenbelt, MD. Edited by Wilmot N. Hess. Washington, DC: National Aeronautics and Space Administration, Science and Technical Information Division, 1964., p. 357},
  volume={50},
  pages={357},
  year={1964}
}

@article{melrose2017,
  title={Coherent emission mechanisms in astrophysical plasmas},
  author={Melrose, DB},
  journal={Reviews of Modern Plasma Physics},
  volume={1},
  number={1},
  pages={5},
  year={2017},
  publisher={Springer}
}

@article{rodriguez2025,
  title={Solar energetic particles injected inside and outside a magnetic cloud: The widespread solar energetic particle event on 2022 January 20},
  author={Rodr{\'\i}guez-Garc{\'\i}a, L and G{\'o}mez-Herrero, R and Dresing, N and Balmaceda, LA and Palmerio, E and Kouloumvakos, A and Jebaraj, IC and Espinosa Lara, F and Roco, M and Palmroos, C and others},
  journal={Astronomy \& Astrophysics},
  volume={694},
  pages={A64},
  year={2025},
  publisher={EDP Sciences}
}

@article{kouloumvakos2022,
  title={The first widespread solar energetic particle event of solar cycle 25 on 2020 November 29-Shock wave properties and the wide distribution of solar energetic particles},
  author={Kouloumvakos, A and Kwon, RY and Rodr{\'\i}guez-Garc{\'\i}a, L and Lario, D and Dresing, N and Kilpua, EKJ and Vainio, R and T{\"o}r{\"o}k, T and Plotnikov, I and Rouillard, AP and others},
  journal={Astronomy \& Astrophysics},
  volume={660},
  pages={A84},
  year={2022},
  publisher={EDP sciences}
}

@article{cohen2024,
  title={Observations of the 2022 September 5 solar energetic particle event at 15 solar radii},
  author={Cohen, CMS and Leske, RA and Christian, ER and Cummings, AC and de Nolfo, GA and Desai, MI and Giacalone, J and Hill, ME and Labrador, AW and McComas, DJ and others},
  journal={The Astrophysical Journal},
  volume={966},
  number={2},
  pages={148},
  year={2024},
  publisher={The American Astronomical Society}
}

@article{khoo2024,
  title={Multispacecraft observations of a widespread solar energetic particle event on 2022 February 15--16},
  author={Khoo, LY and S{\'a}nchez-Cano, B and Lee, CO and Rodr{\'\i}guez-Garc{\'\i}a, L and Kouloumvakos, A and Palmerio, E and Carcaboso, F and Lario, D and Dresing, N and Cohen, CMS and others},
  journal={The Astrophysical Journal},
  volume={963},
  number={2},
  pages={107},
  year={2024},
  publisher={The American Astronomical Society}
}

@article{lin1981,
  author    = {Lin, R. P. and Levedahl, W. K. and Lotko, W.
               and Gurnett, D. A. and Scarf, F. L.},
  title     = {Energetic electrons and plasma waves associated with a
               solar type~{III} radio burst},
  journal   = {The Astrophysical Journal},
  volume    = {251},
  pages     = {364--373},
  year      = {1981},
  publisher = {IOP Publishing}
}

@article{reames1999,
  title={Particle acceleration at the Sun and in the heliosphere},
  author={Reames, Donald V},
  journal={Space Science Reviews},
  volume={90},
  number={3},
  pages={413--491},
  year={1999},
  publisher={Springer}
}

@article{dresing2023,
  title={The 17 April 2021 widespread solar energetic particle event},
  author={Dresing, N and Rodr{\'\i}guez-Garc{\'\i}a, Laura and Jebaraj, IC and Warmuth, A and Wallace, S and Balmaceda, Laura and Podladchikova, T and Strauss, RD and Kouloumvakos, A and Palmroos, Christian and others},
  journal={Astronomy \& Astrophysics},
  volume={674},
  pages={A105},
  year={2023},
  publisher={EDP sciences}
}

@article{ergun1998,
  title={Wind spacecraft observations of solar impulsive electron events associated with solar type III radio bursts},
  author={Ergun, RE and Larson, D and Lin, RP and McFadden, JP and Carlson, CW and Anderson, KA and Muschietti, L and McCarthy, M and Parks, GK and Reme, H and others},
  journal={The Astrophysical Journal},
  volume={503},
  number={1},
  pages={435--445},
  year={1998}
}

@article{thejappa2012,
  title={In situ detection of strong Langmuir turbulence processes in solar type III radio bursts},
  author={Thejappa, G and MacDowall, Robert J and Bergamo, M},
  journal={Journal of Geophysical Research: Space Physics},
  volume={117},
  number={A8},
  year={2012},
  publisher={Wiley Online Library}
}

@article{maksimovic2020,
  title={The solar orbiter radio and plasma waves (RPW) instrument},
  author={Maksimovic, M and Bale, SD and Chust, Thomas and Khotyaintsev, Y and Krasnoselskikh, V and Kretzschmar, M and Plettemeier, D and Rucker, HO and Sou{\v{c}}ek, J and Steller, M and others},
  journal={Astronomy \& Astrophysics},
  volume={642},
  pages={A12},
  year={2020},
  publisher={EDP Sciences}
}

@book{fried1961,
  author = {Fried, Burton D. and Conte, Samuel D.},
  title = {The Plasma Dispersion Function},
  publisher = {Academic Press},
  address = {New York},
  year = {1961}
}

@book{stix1992,
  author = {Stix, Thomas H.},
  title = {Waves in Plasmas},
  publisher = {American Institute of Physics},
  address = {New York},
  year = {1992}
}

@article{reid2014,
  title={A review of solar type III radio bursts},
  author={Reid, Hamish Andrew Sinclair and Ratcliffe, Heather},
  journal={Research in Astronomy and Astrophysics},
  volume={14},
  number={7},
  pages={773--804},
  year={2014}
}

@article{gurnett1975electron,
  title={Electron plasma oscillations associated with type III radio emissions and solar electrons},
  author={Gurnett, Donald A and Frank, Louis A},
  journal={Solar Physics},
  volume={45},
  number={2},
  pages={477--493},
  year={1975},
  publisher={Springer}
}

@article{kontar2001dynamics,
  title={Dynamics of electron beams in the solar corona plasma with density fluctuations},
  author={Kontar, Eduard P},
  journal={Astronomy \& Astrophysics},
  volume={375},
  number={2},
  pages={629--637},
  year={2001},
  publisher={EDP Sciences}
}

@article{mccomas2019probing,
  title={Probing the energetic particle environment near the Sun},
  author={McComas, DJ and Christian, ER and Cohen, CMS and Cummings, AC and Davis, AJ and Desai, MI and Giacalone, J and Hill, ME and Joyce, CJ and Krimigis, SM and others},
  journal={Nature},
  volume={576},
  number={7786},
  pages={223--227},
  year={2019},
  publisher={Nature Publishing Group UK London}
}

@article{schwadron2021new,
  title={A new view of energetic particles from stream interaction regions observed by Parker Solar Probe},
  author={Schwadron, NA and Joyce, CJ and Aly, A and Cohen, CMS and Desai, MI and McComas, DJ and Niehof, JT and M{\"o}bius, E and Lee, M and Bower, J and others},
  journal={Astronomy \& Astrophysics},
  volume={650},
  pages={A24},
  year={2021},
  publisher={EDP Sciences}
}

@article{subashchandar2025parallel,
  title={Parallel and perpendicular diffusion of energetic particles in the near-Sun solar wind observed by Parker Solar Probe},
  author={Subashchandar, Nibuna SM and Zhao, Lingling and Shalchi, Andreas and Zank, Gary and Le Roux, Jakobus and Li, Hui and Zhu, Xingyu and Silwal, Ashok and Guzman, Juan G Alonso},
  journal={The Astrophysical Journal Letters},
  volume={991},
  number={2},
  pages={L30},
  year={2025},
  publisher={The American Astronomical Society}
}

@article{bian2022transport,
  title={Transport of solar energetic particles along stochastic Parker spirals},
  author={Bian, NH and Li, Gang},
  journal={The Astrophysical Journal},
  volume={924},
  number={2},
  pages={120},
  year={2022},
  publisher={The American Astronomical Society}
}

@article{dalla2025solar,
  title={Solar Energetic Particles: new multi-spacecraft views with Solar Orbiter and Parker Solar Probe},
  author={Dalla, Silvia and Rodr{\'\i}guez-Pacheco, Javier and Wimmer-Schweingruber, Robert F and McComas, David J and Cohen, C and Christian, E},
  journal={Proceedings of Science},
  volume={501},
  pages={1413},
  year={2025},
  publisher={Sissa Medialab Srl}
}

@article{pecora2021parker,
  title={Parker Solar Probe observations of helical structures as boundaries for energetic particles},
  author={Pecora, F and Servidio, S and Greco, A and Matthaeus, WH and McComas, DJ and Giacalone, J and Joyce, CJ and Getachew, T and Cohen, CMS and Leske, RA and others},
  journal={Monthly Notices of the Royal Astronomical Society},
  volume={508},
  number={2},
  pages={2114--2122},
  year={2021},
  publisher={Oxford University Press}
}

@article{lorfing, 
    author = {Lorfing, C. Y. and Reid, H. and Gómez‐Herrero, R. and Maksimović, M. and Nicolaou, G. and Owen, C. J. and Rodrı́guez-Pacheco, J. and Ryan, D. F. and Trotta, D. and Verscharen, D.}, 
    title = {Solar Electron Beam—Langmuir Wave Interactions and How They Modify Solar Electron Beam Spectra: Solar Orbiter Observations of a Match Made in the Heliosphere}, 
    journal = {The Astrophysical Journal Letters}, 
    year = {2023}, 
    volume = {959}, 
    issue = {2}, 
    pages = {128}, 
    doi = {10.3847/1538-4357/ad0be3} 
}

@article{pulupa, 
    author = {Pulupa, M.}, 
    title = {Statistics and Polarization of Type III Radio Bursts Observed in the Inner Heliosphere}, 
    journal = {The Astrophysical Journal Supplement Series}, 
    year = {2020}, 
    volume = {246}, 
    issue = {2}, 
    pages = {49}, 
    doi = {10.3847/1538-4365/ab5dc0} 
}

@article{shrivastav2026suppression,
  title={Suppression of Two-Stream and Weibel Instabilities in Ultra-relativistic Electron--Positron Plasma},
  author={Shrivastav, Vivek and Chettri, Mani K and Singh, Hemam D and Singh, Britan and Mukherjee, Rupak},
  journal={Journal of Subatomic Particles and Cosmology},
  pages={100421},
  year={2026},
  publisher={Elsevier}
}

@article{hess2010growth,
  title={Growth of the Langmuir cavity eigenmodes in the solar wind},
  author={Hess, SLG and Malaspina, DM and Ergun, RE},
  journal={Journal of Geophysical Research: Space Physics},
  volume={115},
  number={A10},
  year={2010},
  publisher={Wiley Online Library}
}

@article{gary1985electrostatic,
  title={Electrostatic instabilities in plasmas with two electron components},
  author={Peter Gary, S},
  journal={Journal of Geophysical Research: Space Physics},
  volume={90},
  number={A9},
  pages={8213--8221},
  year={1985},
  publisher={Wiley Online Library}
}

@article{soucek2019direct,
  title={Direct measurement of low-energy electron foreshock beams},
  author={Soucek, Jan and P{\'\i}{\v{s}}a, David and Santol{\'\i}k, Ondrej},
  journal={Journal of Geophysical Research: Space Physics},
  volume={124},
  number={4},
  pages={2380--2392},
  year={2019},
  publisher={Wiley Online Library}
}

@article{lazar2023kappa,
  title={Kappa-distributed electrons in solar outflows: beam-plasma instabilities and radio emissions},
  author={Lazar, Marian and L{\'o}pez, RA and Poedts, Stefaan and Shaaban, Shaaban Mohamed},
  journal={Solar Physics},
  volume={298},
  number={5},
  pages={72},
  year={2023},
  publisher={Springer}
}

@article{kontar2009onsets,
  author  = {Kontar, E. P. and Reid, H. A. S.},
  title   = {Onsets and Spectra of Impulsive Solar Energetic
             Electron Events Observed near the Earth},
  journal = {The Astrophysical Journal Letters},
  year    = {2009},
  volume  = {695},
  number  = {2},
  pages   = {L140--L144},
  doi     = {10.1088/0004-637X/695/2/L140}
}

@article{reid2010density,
  author  = {Reid, H. A. S. and Kontar, E. P.},
  title   = {Solar Wind Density Turbulence and Solar Flare
             Electron Transport from the Sun to the Earth},
  journal = {The Astrophysical Journal},
  year    = {2010},
  volume  = {721},
  number  = {1},
  pages   = {864--874},
  doi     = {10.1088/0004-637X/721/1/864}
}

@article{yoon2024nonthermal,
  author  = {Yoon, Peter H. and L{\'o}pez, Rodrigo A. and
             Salem, Chadi S. and Bonnell, John W. and Kim, Sunjung},
  title   = {Non-Thermal Solar Wind Electron Velocity
             Distribution Function},
  journal = {Entropy},
  year    = {2024},
  volume  = {26},
  number  = {4},
  pages   = {310},
  doi     = {10.3390/e26040310}
}

\end{document}